\documentclass[a4paper,11pt]{article}
\usepackage{imakeidx}
\usepackage{appendix}
\makeindex[columns=2, title=Alphabetical Index, intoc]
\usepackage{jheppub}
\def\form{{\fontfamily{qcr}\selectfont
FORM}}
\def\qgraf{{\fontfamily{qcr}\selectfont
QGraf}}
\def\reduze{{\fontfamily{qcr}\selectfont
REDUZE2}}
\def\kira{{\fontfamily{qcr}\selectfont
Kira}}
\def\geneva{{\fontfamily{qcr}\selectfont
GENEVA}}
\def\MiNNLOPS{{\fontfamily{qcr}\selectfont
MiNNLO$_{\rm PS}$}}

\def\ga{\gamma}

\def\ep{\epsilon}

\newcommand{\Sec}{Sec.~}
\newcommand{\eq}{Eq.~}

\newcommand{\order}[1]{\mathcal{O}(#1)}

\def\mgaga{m_{\gamma\gamma}}
\def\pTgam{p_{T,\gamma}}
\def\etagam{\eta_{\gamma}}
\def\TidotA{\tau}
\def\sigmaLOt{\sigma^{\rm LO}_t}
\def\sigmaLOq{\sigma^{\rm LO}_q}
\def\sigmaLOqt{\sigma^{\rm LO}_{q+t}}
\def\sigmaNLOllW{\Delta\sigma^{\rm NLO}_{qq,W}}
\def\sigmaNLOllZ{\Delta\sigma^{\rm NLO}_{qq,Z}}
\def\sigmaNLOllgam{\Delta\sigma^{\rm NLO}_{qq,\gamma}}
\def\sigmaNLOtlW{\Delta\sigma^{\rm NLO}_{tq,W}}
\def\sigmaNLOtlZ{\Delta\sigma^{\rm NLO}_{tq,Z}}
\def\sigmaNLOtlgam{\Delta\sigma^{\rm NLO}_{tq,\gamma}}
\def\sigmaNLOltgam{\Delta\sigma^{\rm NLO}_{qt,\gamma}}
\def\Cqqp{C_{qq^{\prime}}}
\def\Cqt{C_{qt}}
\def\Ctq{C_{tq}}
\def\Ctt{C_{tt}}
\def\NPLone{\textsf{NPL1}}
\def\NPLtwo{\textsf{NPL2}}
\def\PLone{\textsf{PL1}}
\def\PLtwo{\textsf{PL2}}
\def\PLfour{\textsf{PL4}}
\def\PLthree{\textsf{PL3}}
\def\thetaCS{\theta^{*}}

\newcommand{\qb}{\bar{q}}
\def\TIF{Tif Lab, Dipartimento di Fisica, Universit\'{a} di Milano and
INFN, Sezione di Milano, Via Celoria 16, I-20133 Milano, Italy}
\def\Regensburg{Institut f\"ur Theoretische Physik, Universit\"at Regensburg,\\
93040 Regensburg, Germany}

\newcommand{\manuscriptpreprint}{
\begin{flushright} 
TIF-UNIMI-2026-21
\end{flushright}
}

\title{Next-to-leading order electroweak corrections to diphoton production in gluon fusion}
\author[a,b]{Amlan Chakraborty, }
\author[b]{Raoul R{\"o}ntsch}
\emailAdd{raoul.rontsch@unimi.it}

\affiliation[a]{\Regensburg}
\affiliation[b]{\TIF}

\abstract{
We present next-to-leading order electroweak corrections to diphoton production through gluon fusion, $gg \to \gamma \gamma$, focusing on the interplay between contributions with massless and massive quark loops.  We consider EW corrections with massless internal quarks  and QED corrections to amplitudes with a massive top quark loop. Two-loop diagrams with a virtual photon and massless quarks are obtained analytically, while those involving a virtual $W$ or $Z$ boson or a photon with massive quark loops are obtained using polynomial interpolation of a numerical grid. We study the relative importance of contributions obtained through the interference of these two-loop amplitudes with massless and massive one-loop amplitudes in different regions of the diphoton invariant mass $\mgaga$. 
}
\begin{document}
\manuscriptpreprint

\maketitle

\section{Introduction}

With the Large Hadron Collider (LHC) having concluded its Run 3 and begun preparations for its high luminosity phase,  high-precision studies will become possible not only in the bulk of phase space, but also in the high-energy tails of distributions, where production is kinematically suppressed. A detailed exploration of the complete kinematics for multiple processes is essential not only to build a more detailed picture of the Standard Model (SM),  but also to uncover signs of any Beyond the Standard Model physics that might reveal itself as small discrepancies in the data. 

In this paper, we focus on the production of two prompt photons at the LHC, $pp \to \ga \ga$. This process is important both as a background to Higgs production in the $H \to \ga \ga$ decay mode, as well as for searches for BSM effects in the high-invariant mass regime. Furthermore, its relatively clean experimental signature and large production cross section offers an opportunity to test both theoretical predictions within the framework of perturbative quantum field theory as well as models of non-perturbative effects. This process has been studied by both ATLAS~\cite{ATLAS:2011gau,ATLAS:2012fgo,ATLAS:2021mbt,ATLAS:2026xdr} and CMS~\cite{CMS:2011xtn,CMS:2014mvm}; in particular, the ATLAS analysis of Ref.~\cite{ATLAS:2021mbt} presented several important differential distributions using the complete Run 2 dataset and compared these with theoretical predictions in perturbative QCD.  

At the LHC, diphoton proceeds predominantly through quark-antiquark annihilation, $q\qb \to \ga \ga$, which is known to next-to-next-to-next-to-leading order (N$^3$LO) in QCD~\cite{Czakon:2026zhi}, extending previous results at next-to-next-to-leading order (NNLO)~\cite{Cieri:2015rqa,Catani:2018krb,Campbell:2016yrh,Grazzini:2017mhc,Gehrmann:2020oec,Becchetti:2023wev,Becchetti:2023yat}. NNLO QCD results have also been matched to parton showers in the \geneva\ and \MiNNLOPS\  frameworks~\cite{Alioli:2020qrd,Gavardi:2022ixt} as well as combined with  NNLL~\cite{Cieri:2015rqa} and N$^3$LL$^{\prime}$ accurate~\cite{Neumann:2021zkb} resummed calculations in the $q_T$ formalism. Next-to-leading order (NLO) corrections in the electroweak (EW) coupling are also known~\cite{Bierweiler:2013dja,Chiesa:2017gqx}. 

Additionally, two photons may be produced through through gluon fusion, $gg \to \ga \ga$, proceeding through a loop of virtual quarks. Because of this, it is suppressed by $\order{\alpha_s^2}$ relative to the quark-antiquark annihilation channel. Nevertheless, as is well-known, the LHC provides a large gluon flux which partially compensates for the suppression, and the gluon fusion channel forms a substantial part of the total diphoton rate. This channel is known to next-to-leading order (NLO) in quantum chromodynamics (QCD)~\cite{Maltoni:2018zvp,Chen:2019fla,Becchetti:2023wev,Becchetti:2023yat}. 
NLO EW effects for massless quark loops were computed recently~\cite{Fiore:2023myh,Fiore:2025nlp} and the calculation including massive quark loops was presented a few months ago~\cite{Chen:2026rls}. The results of these two studies are qualitatively in agreement: the NLO EW corrections are small and positive for $m_{\gamma \gamma} \lesssim 300~{\rm GeV}$, after which they become negative, reaching around -5\% at $m_{\gamma \gamma} \simeq 500~{\rm GeV}$ and -10\% at $m_{\gamma \gamma} \simeq 1000~{\rm GeV}$. This raises the interesting question of the impact of including the two-loop amplitudes with massive quarks, which was not fully addressed in Ref.~\cite{Chen:2026rls}. The aim of this article is to study the interplay between EW corrections with massless and massive virtual quarks\footnote{We will refer to these as ``massless'' and ``massive'' amplitudes in the remainder of the article.} in the $gg \to \gamma \gamma$ process.

To do so, we compute the two-loop EW corrections with massless virtual quarks, evaluating master integrals using series expansions~\cite{Pozzorini:2005ff,Aglietti:2007as,Lee:2017qql,Lee:2018ojn,Bonciani:2018uvv,Fael:2021kyg,Moriello:2019yhu,Hidding:2020ytt,Armadillo:2022ugh} and using numerical interpolation grids for Monte Carlo integration~\cite{Breso-Pla:2024pda}. This allows us to consider the relative sizes of the cross sections arising from the interference of these amplitudes with massless and massive one-loop amplitudes in different regions of phase space. We also compute the two-loop QED corrections with massive top quarks, and study the contributions due to their interference with massless one-loop amplitudes.

The remainder of the paper is organized as follows. In \Sec\ref{sec:technical_details}, we discuss the technical details of the calculation, focusing on the computation of the two-loop amplitudes, while the strategy that we adopt for the numerical implementation is detailed in \Sec\ref{sec:numerical_strategy}. We present phenomenological results in \Sec\ref{sec:pheno}, and conclude in \Sec\ref{sec:concl}. 

\section{Technical details}
\label{sec:technical_details}
\subsection{Setup of calculation}
\label{sec:setup}

We are interested in computing the EW corrections to the loop-induced process
\begin{equation}
    gg \to \ga \ga \, .
    \label{eq_gg_gaga_LO}
\end{equation}

In general, computing QCD or EW NLO corrections is very well-understood: one computes the virtual corrections to the Born-level process as well as real emission amplitudes, and then uses a subtraction scheme to extract the singularities of the latter, allowing the two to be summed to obtain a physical result at NLO. In the case of EW corrections, the real emission amplitudes should consider only photon radiation, since the emission of massive electroweak bosons gives rise to experimentally distinct signatures, and moreover is infrared-finite. However, in this case, Furry's theorem requires that the process $gg \to \ga \ga \ga$ is identically zero, as has been pointed out in Refs.~\cite{Fiore:2025nlp,Chen:2026rls}. Thus we only need to concern ourselves with the two-loop corrections to the process \eq\eqref{eq_gg_gaga_LO}, which must be infrared finite and which occupy the same phase space as the leading-order (LO) amplitude.

To evaluate the one- and two-loop amplitudes, we choose the momentum conventions 
\begin{equation} \label{eq:processes}
 g (p_1) + g(p_2)  \to \gamma(-p_3) + \gamma(-p_4) \,,
\end{equation}
so that the momentum conservation condition is $p_1+p_2+p_3+p_4=0$ and the Mandelstam invariants are 
\begin{equation}
s = (p_1+ p_2)^2\,,~ t = (p_1+p_3)^2\,,~u = (p_2+p_3)^2\,,
\end{equation}
with $s+t+u=0$. Consequently, no Euclidean region exists for the process that we are considering.
We write the amplitude for \eq\eqref{eq:processes} as an expansion in the EW coupling
\begin{equation}
\mathcal{A} = 2 \, \alpha_s \alpha_0  \delta^{a_1 a_2} \, \left(A^{(0)} + \frac{\alpha_0}{2\pi} A^{(1)}  + \mathcal{O}({\alpha^2}) \right ) + \mathcal{O}({\alpha_s^3})
\label{eq:total_amplitude}
\end{equation}
where the superscripts indicate the processes that contribute at LO and at NLO EW, $\delta^{a_1 a_2}$ is the color factor with $a_i$ being the index of the adjoint representation of $SU(3)$, and $\alpha_0$ and $\alpha_s$ are the unrenormalized EW and strong couplings, respectively.  

Throughout this paper,  we consider $n_f=5$ massless quarks and take only the top quark to be massive. We can split both the one- and two-loop amplitudes into contributions from the massless quarks, $A^{(0,1)}_q$, and from the top quark $A^{(0,1)}_t$, obtaining
\begin{equation}
    A^{(i)} = \sum_q Q_q^2 A^{(i)}_q + Q_t^2 A^{(i)}_t \, , \qquad \qquad i = 0,1
\end{equation}
where
\begin{equation}
    \sum_q Q_q^2 = 2 Q_u^2 + 3 Q_d^2 \, .
\end{equation}
The $\mathcal{O}(\alpha_0^3)$ interference that arises from squaring \eq\eqref{eq:total_amplitude}  can therefore be split into four contributions
\begin{equation}
\begin{split}
    \Cqqp =  & \sum_{q,q'} Q_q^2 Q_q'^2\,  2 \,{\rm Re}\left( A^{(0)}_q  A_{q'}^{(1)*} \right)\, , \\    
    \Ctq =  & \sum_q Q_q^2 Q_t^2 \,  2\, {\rm Re}\left( A^{(0)}_t  A_q^{(1)*} \right)\, , \\
    \Cqt =  & \sum_q Q_q^2 Q_t^2 \, 2\, {\rm Re}\left( A^{(0)}_q  A^{(1)*}_{t} \right)\, , \\
     \Ctt =  & Q_t^4 \,  2 \,{\rm Re}\left( A^{(0)}_t  A_t^{(1)*} \right) \, .
     \label{eq:interference}
    \end{split}
\end{equation}

Since the purpose of this paper is not to obtain a full result, but instead to understand the impact of the massive amplitudes on top of the massless ones, we neglect the final contribution $\Ctt$. The two-loop amplitude can be further divided according to whether the virtual boson is a photon, $Z$, or $W$ boson. We therefore write 
\begin{equation}
   A^{(1)} = \sum_q Q_q^2 \left( A^{(1)}_{q,\gamma} + A^{(1)}_{q,Z} + A^{(1)}_{q,W} \right) + Q_t^2 \left( A^{(1)}_{t,\gamma} +  A^{(1)}_{t,W}   + A^{(1)}_{t,Z} \right) \, ,
   \label{eq_NLO_massless_split}
\end{equation}
where the second subscript of $A$ indicates the identity of the virtual boson. We note that only those amplitudes with a virtual $W$ boson develop ultraviolet divergences and need to be renormalized; we discuss the details of this in the following section. 

The two-loop amplitudes with an internal massive quark and massive weak bosons are technically the most challenging to compute. Moreover, since we are interested in studying the impact of the massive loops, we choose to neglect these amplitudes, i.e. $A^{(1)}_{t,W/Z}$, and effectively consider only QED corrections to the loops involving massive quarks. Thus we write
\begin{equation}
    C_{qt,\gamma} =   \sum_q Q_q^2 Q_t^2 \, 2\, {\rm Re}\left( A^{(0)}_q  A^{(1)*}_{t,\gamma} \right) \, ,
    \label{eq:interference0t}
\end{equation}
and focus on this correction as well as on $C_{qq^{\prime},V}$ and $C_{tq,V}$, where $V=W,Z,\gamma$ denotes the virtual boson. We note that, even though we do not consider the amplitudes $A_{t,W/Z}$, the remaining two-loop amplitudes are still very demanding to compute. We discuss the details of their calculation in the following subsection.

\subsection{Details of two-loop calculation}
\label{sec:details_of_two_loop_calc}
We begin by decomposing the color-stripped  one- or two-loop amplitudes in Eq.~\eqref{eq:total_amplitude} into a basis of 8 independent Lorentz tensor structures,
\begin{equation}
A(p_1,p_2,p_3,p_4) = \sum_{i=1}^{8} T_i (p_1,p_2,p_3,p_4)\mathcal{F}_i(s,t) \,.
\end{equation}
with form factors $\mathcal{F}_i.$
We work in the 't Hooft-Veltman regularization scheme, where internal states are in $d$ dimensions but the external momenta and polarizations $\epsilon_i$ are kept in four dimensions. Using the cyclic gauge $\epsilon_i \cdot p_{i+1} = 0$ for $i=1,2,3$ and $\epsilon_4 \cdot p_{1} = 0$, we find the following expressions for the tensors 
\begin{align}
\label{eq:tengg}
T_1 &= p_1\!\cdot\!\ep_2 \; p_1\!\cdot\!\ep_3 \; p_2\!\cdot\!\ep_4 \; p_3\!\cdot\!\ep_1, \notag\\
T_2 &= \ep_3\!\cdot\!\ep_4 \; p_1\!\cdot\!\ep_2 \; p_3\!\cdot\!\ep_1 , \quad
T_3 = \ep_2\!\cdot\!\ep_4 \; p_1\!\cdot\!\ep_3 \; p_3\!\cdot\!\ep_1 , \notag\\
T_4 &= \ep_2\!\cdot\!\ep_3 \; p_2\!\cdot\!\ep_4 \; p_3\!\cdot\!\ep_1 , \quad
T_5 = \ep_1\!\cdot\!\ep_4 \; p_1\!\cdot\!\ep_2 \; p_1\!\cdot\!\ep_3 , \notag\\
T_6 &= \ep_1\!\cdot\!\ep_3 \; p_1\!\cdot\!\ep_2 \; p_2\!\cdot\!\ep_4 , \quad
T_7 = \ep_1\!\cdot\!\ep_2 \; p_1\!\cdot\!\ep_3 \; p_2\!\cdot\!\ep_4 , \notag\\
T_8 &= \ep_1\!\cdot\!\ep_2 \; \ep_3\!\cdot\!\ep_4 + \ep_1\!\cdot\!\ep_4 \; \ep_2\!\cdot\!\ep_3 + \ep_1\!\cdot\!\ep_3 \; \ep_2\!\cdot\!\ep_4 \, .
\end{align}
The form factors $\mathcal{F}_i$ can be extracted from $A$ with appropriate projectors $P_j$, defined such that $\sum_{\rm pol} P_j T_i = \delta_{ji}$~\cite{Peraro:2019cjj,Peraro:2020sfm,Caola:2021rqz,Caola:2021izf,Caola:2022dfa,Bargiela:2022lxz,Ahmed:2025osb,Bargiela:2026tcn}.

It is well-known that, when one works in dimensional regularization with $d = 4-2\ep$ dimensions, the definition of $\ga_5$ is ambiguous, and a suitable scheme should be chosen for a given process. In our case, since the external states (gluons and photons) are purely vectorial,  $\ga_5$ appears only due to virtual weak bosons, and at most two $\ga_5$ matrices can appear in any diagram.  We therefore find it convenient to use the Kreimer scheme~\cite{Korner:1991sx,Kreimer:1993bh} which maintains the relations 
  \begin{equation}
\{\gamma^\mu, \gamma_5\} = 0; \quad \gamma_5^2 = 1; \quad \gamma_5^\dagger = \gamma_5\, .
  \end{equation}
  This approach greatly simplifies the Dirac algebra, at the costs of abandoning the cyclicity of the trace. To overcome this, we systematically fix a single point to start evaluating each Dirac trace, ensuring the loss of cyclicity does not affect the consistency of our results. 
  
  Given the above, we now outline our strategy to handle the $\ga_5$ matrices. When two $\ga_5$ matrices are present, we simply use the above relations to anticommute them until we obtain $\ga_5^2=1$. When a single $\ga_5$ is present, we use its Levi-Civita representation, which leads to expressions  such as
\begin{equation}
\epsilon_{\nu_1\nu_2\nu_3\nu_4}
\,q_1^{\nu_1}q_2^{\nu_2}q_3^{\nu_3}q_4^{\nu_4}\,  ,
\end{equation}
where $q_i$ include sums of external momenta $p_i$ as well as loop momenta. Since we have three independent external momenta $p_1, p_2, p_3$, we can construct a Vermaseren-van Neerven basis~\cite{vanNeerven:1983vr} for any loop momentum $\ell$
\begin{equation}
\ell^\mu = \sum_{i=1}^3 c_i\, p_i^\mu + k_\perp^\mu \,.
\end{equation}
Integrating over the perpendicular component produces factors controlled purely by the dimensional parameter $\ep$. Moreover, any contraction of the Levi-Civita tensor with more than the number of linearly independent external momenta must necessarily vanish, as must contractions of the metric and Levi-Civita tensors.
This provides a fully consistent and efficient treatment of the tensor structures in our two-loop amplitude, aligning with modern multiloop techniques such as those described in Refs.~\cite{2408.05137,2506.12253}.

A particular case arises when we have two triangle diagrams, connected by a single $Z$ boson propagator. Each of the triangles may give rise to a trace over a single $\ga_5$ matrix, leading to contractions of two Levi-Civita tensors, which we simplify using the standard identity
\begin{equation} 
\epsilon_{\alpha\beta\gamma\delta}\,\epsilon^{\mu\nu\rho\sigma}
= - \det\!\bigl[\delta_{(\alpha}^{\mu}\,\delta_{\beta}^{\nu}\,\delta_{\gamma}^{\rho}\,\delta_{\delta)}^{\sigma}\bigr]\, ,
\end{equation}
reducing them to determinants of Kronecker deltas.

Having discussed our treatment of the $\ga_5$ matrix, we now outline the procedure that we follow to compute the two-loop matrix elements. 
We begin by generating the relevant Feynman diagrams with \qgraf~\cite{Nogueira:1991ex}, and we note that  there are 956 diagrams at NLO, although many of these are related, e.g. by exchanging virtual $W$ and $Z$ bosons. We then use \form~\cite{Vermaseren:2000nd} to apply the tensor projectors of \eq\eqref{eq:tengg} to the diagrams and perform the algebraic manipulations of the Dirac matrices along the lines discussed above. Looking at the resulting propagators, we identify six families of scalar Feynman integrals, see Figure~\ref{fig:integral_families}. We immediately note that two of them, namely $\PLtwo$~and $\PLthree$,~are identical up to the mass of the virtual vector boson. We have two non-planar sectors, but $\NPLtwo$~can be completely reduced to the other families, leaving us with four independent families. In the case of the families \PLfour~and \NPLone, the virtual particle must be a $W$ boson. For the two-loop QED correction with full top mass dependence, only family $\PLone$~is needed. The full sets of denominators for the families of scalar integrals are listed in Tables~\ref{tab:ggdiphoton_integral_families} and~\ref{tab:ggdiphoton_fulltop_plone} for amplitudes with massless and massive virtual quarks, respectively. 
 The six families contain $36\,899$  scalar integrals across the massless-quark contributions and $9\,506$ scalar integrals in the top-quark contribution.

\input{ggdiphoton_ew_family_diagrams}

We note that the integrals arising from the Feynman diagrams include those with the base momentum assignments as indicated in \Fig\ref{fig:integral_families}~as well as integrals obtained from momentum crossing. In the case of the planar diagrams for massless quark loops, we employ a swap $p_1 \leftrightarrow p_2$ and a cyclic permutation $p_1 \to p_2,\, p_2 \to p_3,\, p_3 \to p_1$. In the case of \NPLone, we use these two crossings as well as $p_1 \leftrightarrow p_2,\, p_3 \leftrightarrow p_4$. For the amplitudes with full top mass dependence, the required crossings are $p_1 \leftrightarrow p_2$ and $p_1 \to p_2,\, p_2 \to p_3,\, p_3 \to p_4,\, p_4 \to p_1$. 

We then use \reduze~\cite{Studerus:2009ye,vonManteuffel:2012np} to find the symmetry relations between the integrals and  \kira~\cite{Maierhofer:2017gsa,Klappert:2020nbg} based on finite field arithmetic~\cite{vonManteuffel:2014ixa, vonManteuffel:2016xki,Peraro:2016wsq,Peraro:2019svx} and integral-by-parts (IBP) identities~\cite{Tkachov:1981wb,Chetyrkin:1981qh} to relate the integrals to a minimal independent basis set of Master Integrals (MIs). Altogether we find 249 master integrals, including all of the crossings, the majority of which can be expressed in terms of generalized polylogarithms. The remaining master integrals are solved using the series expansion method for a fixed number of points on a grid in the $s$ and $t$ variables. We will discuss the details of this, as well as the interpolation during Monte Carlo integration, in \Sec\ref{sec:numerical_strategy}.

  Before doing so, we turn to the ultraviolet renormalization of the two-loop amplitude. 
  At this perturbative order, the strong coupling does not need to be renormalized, as UV divergences appear due to the EW insertions only, 
  either from self-energy diagrams on the external photons, or from diagrams where virtual bosons couple to the quark lines, modifying the effective quark--photon coupling. We write the 
   renormalized two-loop amplitude as
\begin{equation}
A^{(1)}_{\text{ren}}
= A^{(1)}_{\text{bare}}
+ 2\,\left( \delta Z_\gamma\ + \delta^{\text{vertex}}_{\text{EW}}\right)A^{(0)}
\, ,
\label{eq:UV_renorm}
\end{equation}
where $\delta^{\text{vertex}}_{\text{EW}}$ arises due to the coupling renormalization on each external photon leg, and 
\begin{equation}
\delta Z_\gamma 
= \frac12\,\delta Z_{AA} 
+ \frac{s_W}{2 c_W}\,\delta Z_{ZA} 
+ \delta Z_e \, ,
\end{equation}
encapsulates the combined effect of photon wavefunction renormalization, photon--$Z$ mixing, and coupling renormalization on each external photon leg.

We employ the onshell renormalization scheme for $\alpha$, in which the electromagnetic coupling renormalization coefficient $\delta Z_e$ satisfies the relation
\begin{equation}
\delta Z_e 
= -\frac12\,\delta Z_{AA} 
- \frac{s_W}{2 c_W}\,\delta Z_{ZA}\, ,
\label{eq:relation_oss}
\end{equation}
and hence the photon wavefunction renormalization and QED coupling renormalization exactly cancel, and $\delta Z_\gamma=0$. This leaves us with only counterterms due to the vertex renormalization
\begin{equation}
A^{(1)}_{\text{ren}}
= A^{(1)}_{\text{bare}}
+ 2\,\delta^{\text{vertex}}_{\rm EW}  A^{(0)} \,.
\label{eq:UV_renorm_OSS}
\end{equation}
As a check on our calculation, however, we compute all three terms in \eq\eqref{eq:relation_oss} and verify this relation. Here, we note a subtlety in the computation of the UV divergences arising due to quark loop insertions in the photon wavefunctions, i.e. those that are  absorbed with the renormalization of the photon wavefunction, associated with the coefficients $\delta Z_{AA}$ and $\delta Z_{ZA}$. In the massless limit, these bubble diagrams give rise to scaleless integrals, which are zero in dimensional regularization.  This  encodes an exact cancellation between ultraviolet and infrared divergences,
\begin{equation}
\left(\frac{1}{\epsilon_{\text{UV}}} - \frac{1}{\epsilon_{\text{IR}}}\right) = 0.
\end{equation}
In the $\overline{\text{MS}}$ scheme, this is treated by systematically subtracting the UV pole, effectively removing these diagrams. In the on-shell scheme, one introduces a small fermion mass regulator to explicitly separate UV and IR poles, with the former being absorbed into the $\delta Z_{AA}$ and $\delta Z_{ZA}$. The fermion mass is then set equal to the renormalization scale, effectively removing it from all expressions,  
and leaving an amplitude that is both UV finite and consistent with the physical on-shell photon field normalization~\cite{Denner:1991kt,Denner:2019vbn}.

The one-loop and bare two-loop helicity amplitudes can be expressed in terms of  helicity structures $h_j$  and projections of the amplitude onto the tensors $\TidotA^{(i)}_j = T_j \cdot A^{(i)}$ for $j = 1, \ldots 8$ and $i=0,1$. Including the renormalization-scale prefactors, we write 
\begin{equation}
\begin{split}
    A^{(0)} &= \left( \frac{\mu^2}{s}\right)^{\epsilon} (h_0 + \epsilon h_1 + \ldots)_j(\TidotA_0^{(0)} + \epsilon \TidotA_1^{(0)} + \ldots)_j \\
    A^{(1)}_{\rm bare} &=\left( \frac{\mu^2}{m_W^2} \right)^{2\epsilon} (4\pi)^{\epsilon} e^{\epsilon \gamma_E} \left(h_0 + \epsilon h_1 \right)_j \left(\frac{\TidotA_{-1}^{(1)}}{\epsilon} + \TidotA_0^{(1)}\right)_j
    \, ,
\end{split}
\end{equation}
where  we have shown the explicit UV pole in the bare amplitude. We have extracted the scales $s$ and $m_W^2$ from the one-loop and two-loop amplitudes, respectively, so that the terms $h_i$ and $\tau_i$ are dimensionless. Writing the counterterm as~\cite{Denner:1991kt,Denner:2019vbn}
\begin{equation}
    \delta^{\text{vertex}}_{\rm EW} = \left( \frac{-1}{4\sin^2\theta_W}\right) \frac{1}{\epsilon}(4\pi)^{\epsilon} e^{-\epsilon \gamma_E}  \left( \frac{\mu^2}{m_W^2} \right)^{\epsilon} \, ,
\end{equation}
we obtain an expression for the renormalized amplitude that reads
 \begin{equation}
 \begin{split}
     A_{\rm ren}^{(1)} = &\frac{1}{2 \sin^2\theta_W} A^{(0)}\left( 2\gamma_E + \log\left( \frac{s}{m_Z^2}\right)+ \log\left( \frac{m_W^2}{m_Z^2}\right) \right) - \frac{1}{2 \sin^2\theta_W}  h_0 \TidotA_{1}^{(0)} + \\ 
     & 4\left[ c_{-1} A_0^{(0)} \log\left( \frac{m_Z^2}{m_W^2}\right) + \frac{1}{4} h_0 \TidotA_0^{(1)} \right]  \, ,
     \label{eq:A1renfinal}
     \end{split}
 \end{equation} 
 where the sum over the eight helicity configurations is understood. We obtain relatively simple analytic expressions for the $h_0 \TidotA_1^{(0)}$ term, while the $h_0 \TidotA_1^{(1)}$ term is more complicated, containing integrals that cannot be expressed in terms of generalized polylogarithms (GPLs), and we discuss how we evaluate it in the following section. 
 
After having performed the UV renormalization as in \eq\eqref{eq:UV_renorm_OSS}, we are left with a purely finite result for the virtual EW correction $\mathcal{A}^{(1)}_{\rm ren}$, since, as we mentioned above, there are no IR poles. At this point, we only need to evaluate the master integrals and from there obtain the amplitude.  We discuss this in the following section.

\section{Numerical evaluation strategy}
\label{sec:numerical_strategy}

As mentioned in the previous section, some of the MIs can be expressed in terms of GPLs. In particular, the QED corrections with massless quarks, $A_{q,\gamma}^{(1)}$, can be written in this manner, and we do not need to discuss their evaluation further. This is not true for the remaining two-loop amplitudes, where non-planar diagrams give rise to integrals which cannot be expressed in terms of GPLs. We evaluate these integrals and the corresponding amplitudes numerically on a fixed  grid of points in the Mandelstam invariants $s$ and $t$, using  series expansion methods with very high precision. We then use polynomial interpolation on these grid points to evaluate the amplitudes during Monte Carlo integration. We discuss these two stages here.

\subsection{Evaluation of amplitudes}
\label{subsec:noncanonical_DE}

After integration-by-parts reduction, the master integrals are collected
into a vector $\vec I(\vec{x},\epsilon)$, where $\vec{x}$ denotes a set of dimensionless kinematic variables and
$\epsilon$ is the dimensional regulator.  The master integrals satisfy first-order differential
equations of the form
\begin{equation}
  \partial_{x_i}\vec I(\vec{x},\epsilon)
  =
  A_i(\vec{x},\epsilon)\,
  \vec I(\vec{x},\epsilon).
  \label{eq:generic_DE}
\end{equation}

For multi-scale integral families, transforming the complete system into
a strictly canonical, $\epsilon$-factorized form~\cite{Kotikov:2010gf,Henn:2013pwa} may require algebraic
changes of variables involving square roots of non-trivial kinematic
polynomials.  While such transformations can simplify the formal
analytic structure of the system, they are not necessarily optimal for
a purely numerical treatment, which is our aim.  In particular, the introduction and
rationalization of additional square roots can lead to substantially
more complicated variables, making the physical scattering region less transparent and complicating the analytic continuation between different kinematic regions.

We therefore do not insist on obtaining a fully canonical form for every
integral family.  Instead, we work with a basis for which the singularity structure is sufficiently simple to allow a direct expansion in $\epsilon$ and a stable recursive construction of the amplitude using local  power series~\cite{Pozzorini:2005ff,Aglietti:2007as,Lee:2017qql,Lee:2018ojn,Bonciani:2018uvv,Fael:2021kyg,Moriello:2019yhu,Hidding:2020ytt,Armadillo:2022ugh}. This enables
us to retain comparatively simple kinematic variables and keeps the
positions of physical thresholds and pseudo-thresholds explicit. 

We proceed by expanding the master integrals in the dimensional regulator,
\begin{equation}
  \vec I(x,\epsilon)
  =
  \sum_{k=k_{\min}}^{k_{\max}}
  \epsilon^k\,\vec I^{(k)}(x),
  \label{eq:epsilon_expansion}
\end{equation}
and solve the differential equations numerically order-by-order in $\epsilon$. We do so by considering a local expansion point $x=x_0$, and represent the solution by a generalized Frobenius series, for which an individual master integral takes the form
\begin{equation}
  I(x)
  =
  \sum_{\lambda}
  (x-x_0)^{\lambda}
  \sum_{n=0}^{N}
  \sum_{p=0}^{p_{\max}}
  c_{\lambda n p}\,
  (x-x_0)^n
  \log^p(x-x_0).
  \label{eq:frobenius_ansatz}
\end{equation}
The allowed exponents $\lambda$ are determined by the local singular
structure of the differential-equation system, while logarithmic terms are
included whenever required by degenerate exponents or by the expansion
of $\epsilon$-dependent powers~\cite{Moriello:2019yhu,Prisco:2025wqs}. The coefficients $c_{\lambda n p}$ in Eq.~\eqref{eq:frobenius_ansatz} are determined
recursively. 
At an ordinary point, the recursion starts from the master-integral values
$\vec{I}^{(k)}(x_0)$ at each order in $\epsilon$. At a regular singular
point, the initial data are the independent leading coefficients of the
Frobenius series, which we fix by matching to known master-integral values
at a nearby regular point within the region of convergence. Once the
boundary data at the expansion point are known, substitution of the
Frobenius ansatz into the differential equations determines the higher-order
coefficients in both the local expansion variable and $\epsilon$. This
implementation allows us to use the same numerical machinery both around
ordinary points and around regular singular points.

However, a local Frobenius expansion can only be trusted inside a region
determined by the nearest singularity of the differential-equation
system.  Consequently, a single expansion is, in general, insufficient
to connect a boundary point to a distant physical phase-space point. 
We therefore propagate the solution through a sequence of local
expansions.  Starting from a point where the master integrals are known,
we select a new point inside the safe convergence region of the current
series, evaluate the integrals there, and use the result as the boundary
condition for the next expansion. 

The maximum allowed step size is chosen relative to the distance from
the current expansion point to the nearest singularity.  If the desired
target lies beyond the allowed range of one local expansion, additional
intermediate points are introduced automatically.

In this way, the global numerical solution is constructed as a sequence
of short and well-controlled local transports rather than as one long
analytic continuation.  This is particularly important close to
thresholds and pseudo-thresholds, where the convergence domain of a
single expansion can become small. 
For a system depending on two variables, an important consistency check
is the integrability condition
\begin{equation}
  \partial_{x_2}A_1
  -
  \partial_{x_1}A_2
  +
  [A_1,A_2]
  =0 \, .
  \label{eq:flatness_condition}
\end{equation}
This is checked at the level of differential equations as well as for master integrals when these are known in terms of GPLs.

In order to validate our results, we compare the finite part of the unrenormalized two-loop helicity amplitude that we obtain with those given in Ref.~\cite{Fiore:2025nlp} at the point $s_{12}=3.80115\,m_V^2$, $s_{13}=-1.91294\,m_V^2$, with $m_V = m_W$ for amplitudes with a virtual $W$ and $m_V = m_Z$ for amplitudes with a virtual $Z$ or $\gamma$. We typically find agreement at the level of $10^{-5}$, although for some configurations the agreement degrades to around $10^{-2}$.

\subsection{Recursive construction of the phase-space grid}
\label{subsec:recursive_grid}

The same local-transport approach is used to construct a 
two-dimensional grid in variables $x$ and $y$ related to Mandelstam invariants $s$ and $t$, respectively, from which the amplitudes can be interpolated. The mapping of $(s,t) \to (x,y)$ will be given in the following subsection.   Instead of transporting
each point independently from the original global boundary, the solution
is propagated recursively through neighbouring grid points.

We label the grid points by $P_{m,n}$, where $m$ and $n$ denote the indices of the $x$ and $y$ respectively. Thus, for a fixed value of the $x$, the points in $y$ define one complete grid row. 
The required value at the point $P_{m+1,n+1}$ can be obtained using the values either at the point $P_{m,n+1}$ or at the point $P_{m+1,n}$ as boundary conditions. 

However, one has to be careful to avoid singularities when evaluating the amplitudes and constructing the grid, as alluded to above. In practice, we begin by dividing the grid into subregions which are free of physical singularities. In each of these subregions, the points are evaluated in each row, i.e. the point $P_{m,n+1}$ is determined using the point $P_{m,n}$  as a boundary condition. Once a row is complete, the first point in a new row, $P_{m+1,1}$ is determined using $P_{m,1}$ as the boundary condition. However, additional spurious singularities arise in the master integrals. Although these are unphysical and will cancel when the master integrals are combined into amplitudes, their numerical evaluation requires extra care. We  identify these spurious singularities from the denominators in the differential equations. Near the singular regions, we also evaluate the points column-wise, i.e. obtaining $P_{m+1,n}$ using $P_{m,n}$ as boundary condition.  This gives two possible values for points near singular regions, and we choose the one which displays a better  series convergence. The same strategy is also used near the Regge region. Thus the precise transport path can differ between integral families, and is dictated by whichever direction is preferable according to the singularity structures.

Throughout this procedure, a maximum transport distance is imposed for every step.  Whenever two
neighboring physical grid points are too far apart for a single
expansion, auxiliary intermediate points are inserted and the transport
is subdivided accordingly.

We  stress that the working precision used for recursively generated boundary values is
chosen higher than the final precision required for the amplitude to avoid a gradual loss of accuracy after many transport steps.
Selected points are additionally recomputed from independent boundaries
or with {\tt AMFlow}~\cite{LiuMa:2022AMFlow,Huang:2026rjb} in order to monitor the
accumulation of numerical errors. 

Once the expansion procedure is completed, we can reassemble the master integrals into a complete two-loop helicity amplitude, which, if needed, is renormalized as discussed in Sec.~\ref{sec:details_of_two_loop_calc}. We then multiply it by the corresponding one-loop helicity amplitude and sum over all helicity configurations
to produce a real number $\Cqqp$, $\Ctq$ or $C_{qt,\gamma}$, cf. Eq.~\eqref{eq:interference}. These numbers then make up the two-dimensional grid used for interpolation. We discuss the details of the numerical interpolation in the following subsection.

\subsection{Numerical interpolation of amplitude}

In the previous two subsections, we have described the evaluation of MIs on a two-dimensional grid of pre-defined values of partonic Mandelstam invariants $s$ and $t$. In this section, we will discuss how such points are selected, how the interpolation is performed, and how this procedure is validated. 

We begin by noting that the final-state phase space for a $2 \to 2$ process is two-dimensional, so that we can use a simple polynomial interpolation instead of a more elaborate strategy which might be required for a higher-dimensional problem. We follow the prescription outlined in  Ref.~\cite{Breso-Pla:2024pda} closely. We begin by choosing Chebychev nodes of the first kind on the interval $[-1,1]$ in two dimensions
\begin{equation}
\begin{split}
    \tilde{x}_i  =& \cos\left( \frac{2i - 1}{n_s}\pi\right), \qquad i = 1,\ldots,n_s\; ; \\
    \tilde{y}_i  =&  \cos\left( \frac{2i - 1}{n_t}\pi\right), \qquad i = 1,\ldots,n_t.
    \end{split}
\end{equation}
which, as the authors of Ref.~\cite{Breso-Pla:2024pda} point out, avoids the Runge phenomenon associated with interpolation on uniformly-spaced grid points. Indeed, these nodes cluster towards the boundaries of the interval, which is particularly useful
for scattering amplitudes, which often vary more rapidly near phase-space boundaries than in the central region. An additional advantage of this choice is that the endpoints themselves are not included. This allows us to resolve the behaviour of the amplitudes close to the physical boundaries
without requiring amplitude evaluations exactly at potentially singular or numerically delicate configurations.

We then construct the grid of $n_s$ points in $s$ and $n_t$ points in $t$ by writing
\begin{equation}
\begin{split}
    s_i =& \frac{s_{\rm min}}{1-x_i^2 \beta_{\rm max}^2}, \qquad \qquad \beta_{\rm max}^2 = 1 -  \frac{s_{\rm min}}{s_{\rm max}} \, ,\\
    t_i=& -y_i t_{\rm max} - (1-y_i) t_{\rm min}\, .
    \label{eq:st_to_xsxt}
\end{split}
\end{equation}
where $x_i = (\tilde{x}_i+1)/2$ and $y_i = (\tilde{y}_i+1)/2$ so that $0 < x_i, y_i \le 1$. 

In order to construct the grids, we divide the phase space into three regions:
\begin{equation}
    \begin{split}
        {\rm region~I:}~& 60~\rm{GeV} < \mgaga < 200~{\rm GeV} \, ;\\
        {\rm region~II:}~& 200~\rm{GeV} < \mgaga < 500~{\rm GeV} \, ;\\
        {\rm region~III:}~& 500~\rm{GeV} < \mgaga < 1000~{\rm GeV} \, ,
        \end{split}
        \label{eq:mgamgam_windows}
\end{equation}
and we will use these regions in presenting our phenomenological results in the following section, allowing us to assess the behavior of the NLO EW corrections and the impact of the massive quarks in the loops over a broad range of energies. In each of these regions, we create a grid of $3600 = 60 \times 60$ points, with $s_{\rm min,max}$ defined by the boundaries of the corresponding region. For each value of $s$, we have 
\begin{equation}
    (p_{T,\gamma}^{\rm min})^2 < |t| < s - (p_{T,\gamma}^{\rm min})^2(1-e^{-2|\eta_{\gamma}^{\rm max}|})\, ,
    \label{eq:tcondition}
\end{equation}
where we require the photon to have transverse momentum $p_{T,\gamma} > p_{T,\gamma}^{\rm min}$ and pseudorapidity $\eta_{\gamma} < |\eta_{\gamma}|$. Eq.~\eqref{eq:tcondition} defines the values of $t_{\rm min,max}$.

We use the approach described in the previous two sections to assign a value for the amplitudes-squared summed over helicity configurations and all appropriate quark generations,  for each of the grid points. In the case of the UV-finite amplitudes, we construct the quantities $C_{qq^{\prime},Z}$ and $C_{qt,\gamma}$ directly and store these in the grids. In the case of the virtual $W$ boson, we carry out the renormalization procedure discussed previously, and store the quantity in square brackets on the second line of Eq.~\eqref{eq:A1renfinal}, multiplied by the appropriate one-loop amplitude and summed over helicities, in the grid. We emphasize that the grids \emph{do not} provide a complete description of  $C_{qq,W}$, $C_{tq,W}$; for this, one needs to include the terms on the first line of Eq.~\eqref{eq:A1renfinal}. However, as mentioned after this equation, this can be done without much ado.

Having constructed the grids, we then employ the barycentric representation (cf.~Ref.~\cite{Breso-Pla:2024pda}) and perform two successive one-dimensional interpolations, so that the result at an arbitrary point $\bar{x}_s,\bar{x}_t$ is given by
\begin{equation}
  \widetilde f(\bar{x}_s,\bar{x}_t)
  =
  \frac{
  \displaystyle
  \sum_{i,k=1}^{N}
  \frac{w_i^{(x)}}{\bar{x}_s-x_i} \frac{w_k^{(y)}}{\bar{x}_t-y_k}\,f_{ik} 
  }{
  \displaystyle
  \sum_{i,k=1}^{N}
  \frac{w_i^{(x)}}{\bar{x}_s-x_i} \frac{w_k^{(y)}}{\bar{x}_t-y_k}
  }\, ,
  \label{eq:barycentric_formula}
\end{equation}
where $w_i^{(x)} = \prod_{i \ne j} (x_i - x_j)^{-1}$ and $w_i^{(y)} = \prod_{i \ne j} (y_i - y_j)^{-1}$  are the barycentric weights, $f_{ik}$ is the value of the amplitude-squared at the grid point $i,k$, and $\tilde{f}$ is its approximation. The points $\bar{x}_x,\bar{x}_t$ can be obtained for Mandelstam invariants $s,t$ by inverting the relations of Eq.~\eqref{eq:st_to_xsxt}. We also, optionally, multiply the numerator on the right-hand side of 
Eq.~\eqref{eq:barycentric_formula} by $\theta(d_{\rm max} - $
$\sqrt{(\bar{x}_s - x_i)^2 + (\bar{x}_t - y_k)^2})$, which removes grid points that are sufficiently far away from the point $(\bar{x}_s,\bar{x}_t)$.

We validated the accuracy of the interpolation method by performing it at LO, considering massless virtual quarks, where the exact results are known. We performed a Monte Carlo integration over each of the invariant mass windows defined in Eq.~\eqref{eq:mgamgam_windows} and compare the exact and interpolated results point-by-point. We found that, at most, $5$ \% of the phase space points have a relative difference of more than $2\times 10^{-3}$ between these two values, although in most of the regions fewer than $0.1\%$ of points had a relative difference of this magnitude. This translates into a bin-by-bin relative difference of less than 1\% for the $\mgaga$ spectrum. Considering that the interpolation procedure will be applied to the NLO EW \emph{corrections} to $gg \to \gamma \gamma$, which are anticipated to be at the 10\% level at most, we conclude that the associated theoretical uncertainty should be negligible. Nevertheless, in order to assign a value to this uncertainty, we perform the interpolation of the NLO EW amplitudes for two different values of $d_{\rm max}$ when computing phenomenological results.

\subsection{Analytic threshold expansion for the top mass QED contribution}

We find that polynomial interpolation can be unreliable in the two-loop amplitudes near the top pair production threshold. We therefore use a threshold expansion to evaluate the two-loop QCD--QED corrections with virtual top quarks in the range \(310~\mathrm{GeV}\leq\mgaga \leq370~\mathrm{GeV}\). We use a local Frobenius expansion of the master integrals in two variables, the top-quark velocity \(\beta=\sqrt{1-4m_t^2/(s+i0)}\) and the dimensionless variable \(a=-(t+m_t^2)/(4m_t^2)\). At fixed \(s\), the scattering angle is specified by the ratio \(x=-t/s\), and our expansion variable is \(a=sx/(4m_t^2)-1/4\). The expansion about \((\beta,a)=(0,0)\) is thus centred at the top-pair threshold and at \(x=1/4\). The \(+i0\) prescription selects the physical branch on both sides of threshold. We determine the series coefficients from the differential equations and fix the integration constants by matching to numerical values of the master integrals at regular phase-space points. Related threshold expansions have been used for diphoton, dijet and photon-plus-jet production~\cite{Becchetti:2025HeavyDiphoton,Coro:2025HeavyDijet}, and a similar matching procedure has been used for top-pair production~\cite{Buccioni:2026TopThreshold}. 
To reach angles where the truncated double series gives insufficient accuracy, we keep \(s\) fixed and continue the master integrals in \(a\) using a sequence of local Taylor expansions. 

We then combine the master integrals with the reduction coefficients and helicity projectors to obtain the two-loop helicity amplitudes. At \(t=u=-s/2\), the projectors have an apparent singularity. We evaluate the finite limit by extrapolating symmetrically from either side. We check the two-loop amplitudes at selected phase-space points using independent {\tt AMFlow} evaluations~\cite{LiuMa:2022AMFlow,Huang:2026rjb}. The analytic expansions of the amplitude around the top-quark pair-production threshold are available from the authors upon request.

\section{Collider phenomenology}
\label{sec:pheno}

We are now able to present our results for $gg \to \gamma \gamma$ including the NLO electroweak corrections, as detailed above. We consider the Large Hadron Collider at the upcoming $\sqrt{s} = 14$~TeV run, and use the NNPDF40\_nnlo\_as\_01180\_qed parton distribution function set~\cite{NNPDF:2024djq} with $\alpha_s(m_Z) = 0.118$, accessed through the LHAPDF library~\cite{Buckley:2014ana}.  We follow the approach of Ref.~\cite{Fiore:2025nlp} and impose cuts of $p_{T,\gamma} > 30$~GeV, $|\eta_\gamma| < 2.5 $ and  $R_{\gamma \gamma} > 0.4$ on the final-state photons. We employ masses $m_Z = 91.1876$~GeV, $m_W = 80.398$~GeV, and $m_t = 173.2$~GeV,  consider five massless quark flavors and a unit CKM matrix, and set the weak mixing angle to be $\sin^2\theta_W = 1 - m_W^2/m_Z^2$ and the factorization and renormalization scale $\mu_R = \mu_F = \mu_{\gamma \gamma}/2$. Since the external photons are onshell, we evaluate two powers of the QED coupling at $Q^2=0$ while the third power is evaluated at $Q^2=m_Z^2$. The values of the QED coupling at these scales are  $\alpha(0)=7.29735 \times 10^{-3}$ and $\alpha(m_Z)=7.75487 \times 10^{-3}$. 

As discussed above, we divide the phase space region into three windows: a low mass (LM) window $60~\rm GeV < m_{\gamma\gamma} < 200~{\rm GeV}$, and intermediate mass (IM) window $200~\rm GeV < m_{\gamma\gamma} < 500~{\rm GeV}$ and a high mass (HM) window $500~\rm GeV < m_{\gamma\gamma} < 1000~{\rm GeV}$. In each of these windows, we compute the leading order fiducial cross section considering  only five massless flavors of quarks ($\sigmaLOq
$), the massive top quark alone ($\sigmaLOt$), and all six quarks ($\sigmaLOqt$). We also compute the NLO EW corrections, denoting these by $ \sigma^{\rm NLO}_{m,V}$ where $V = \{W,Z,\gamma\}$ indicates the virtual boson and $m=\{qq^{\prime},tq,qt\}$ indicates whether the one- and two-loop results are considered with massless or massive internal quarks, following the notation of Eqs.~\eqref{eq:interference} and~\eqref{eq:interference0t}. Our results are obtained by performing the amplitude interpolation with $d_{\rm max} \to \infty$ (cf.~\Sec\ref{sec:numerical_strategy}) and we repeated the computations with  $d_{\rm max} = 1$ in order to assess the  uncertainty originating from interpolations. In all fiducial cross sections that we will discuss, the difference between these results is smaller than the Monte Carlo uncertainty, and hence we do not report it in what follows.

The results are presented in Table~\ref{tab:xsecs}. Starting with the LO values, we observe a negative interference between the massless and massive amplitudes in the LM window, which rises to around 2\% in the IM window. This interference becomes positive and large at high invariant masses, enhancing the cross section by around 20\% in the high mass regime.

Turning to the NLO EW corrections, we can see that, in the LM region, the contribution from the virtual $W$ boson and massless quarks is strongly dominant, being a factor of 25 largest than the next-largest contribution, and the total EW correction is around 3 per mille. The contributions arising from massive one-loop amplitudes interfered with massless two loop amplitudes are suppressed by several orders of magnitude in this window. These contributions become more relevant in the IM regime where, for example, the magnitude of the contribution from $\sigmaNLOtlW$ exceeds that from $\sigmaNLOllZ$ and is comparable to that from $\sigmaNLOllgam$. In contrast, $\sigmaNLOtlZ$ and $\sigmaNLOtlgam$ contribute only at the percent level to the total EW correction, which is around one per mille in this window. The situation changes when we consider the HM tail, where the EW correction is relatively large, at the level of around $-4\%$. Interestingly, this correction is still dominated by $\sigmaNLOllW$, but this correction is now negative, whereas it was positive in the other two mass windows. The subleading  contribution comes from $\sigmaNLOtlW$, with all other contributions being around two orders of magnitude smaller.

\begin{table}
    \centering
    \begin{tabular}{|c|c|c|c|}
    \hline
         &   $60~\rm GeV < m_{\gamma\gamma} < 200~{\rm GeV}$  & $200~\rm GeV < m_{\gamma\gamma} < 500~{\rm GeV}$ &  $500~\rm GeV < m_{\gamma\gamma} < 1000~{\rm GeV}$ \\
         \hline
          \hline
         $\sigmaLOq$ & $8077(1)$ & $212.8(1)$ & $3.949(1)$ \\
         $\sigmaLOt$ & $3.425(1) \times 10^{-3}$ & $0.4063(1)$ & $0.1760(1)$ \\
        $\sigmaLOqt$ & $8074(1)$ & $208.4(1)$ & $4.982(1)$ \\
        \hline
        $\sigmaNLOllW$ & $24.56(1)$ & $0.2015(1)$ & $-0.1596(1) $ \\
        $\sigmaNLOllZ$ & $-0.6568(1)$ & $1.6941(5) \times 10^{-2}$ & $2.6960(2) \times 10^{-3}$ \\
        $\sigmaNLOllgam$ & $1.048(1)$ & $0.1376(1)$ & $3.0201(2) \times 10^{-3}$  \\
        $\sigmaNLOtlW$ & $-2.1790(1) \times 10^{-2}$ & $-9.3795(5) \times 10^{-2}$ & $-4.9366(3) \times 10^{-2}$ \\
        $\sigmaNLOtlZ$ & $1.0492(1) \times 10^{-3}$ & $4.3651(1) \times 10^{-3}$ & $1.0427(1) \times 10^{-3}$ \\
        $\sigmaNLOtlgam$ & $6.7655(6) \times 10^{-4}$ & $2.9264(1) \times 10^{-3}$ & $1.1196(1) \times 10^{-3}$ \\
        $\sigmaNLOltgam$ & $-5.408(1) \times 10^{-3}$ & $-5.665(2) \times 10^{-3} $ & $1.381(1) \times 10^{-3}$ \\
        \hline
    \end{tabular}
    \caption{Fiducial cross sections in low-, medium- and high-mass windows for the gluon fusion contribution to $pp \to \gamma \gamma$ at the 14 TeV LHC. LO results are shown for massless virtual quarks only, for virtual top quark only, and for all six flavors of virtual quarks. NLO EW results are shown according to the type of virtual EW boson and virtual quarks. All values are in femtobarns. Monte Carlo uncertainties on the last digit are shown in parentheses. See text for further details.}
    \label{tab:xsecs}
\end{table}

\begin{figure}
    \centering
    \includegraphics[width=0.7\linewidth]{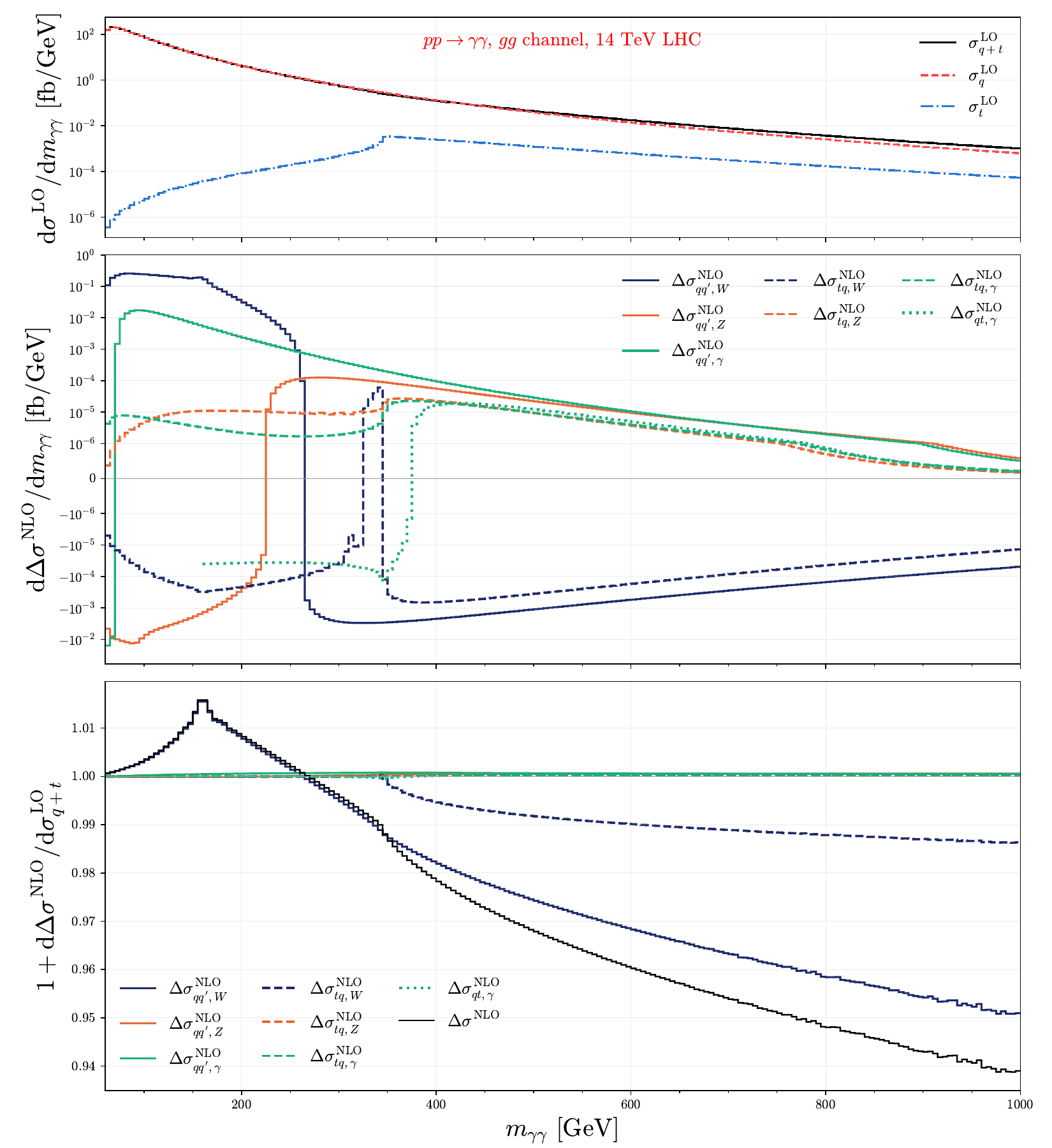}
    \caption{LO and NLO EW contributions to the invariant mass of the diphoton system $m_{\gamma\gamma}$ in the process $gg \to \gamma \gamma$ at the 14 TeV LHC. The LO results, separated into contributions from massless internal quarks, internal top quarks, and all six quark flavors, are shown in the upper pane. The NLO EW corrections, due to different combinations of virtual EW bosons and massless/massive quark loops at one- and two-loop order, are shown in the middle pane. The lower pane shows the ratio of these corrections to the LO result. See text for details.}
    \label{fig:mgamgam}
\end{figure}

We turn now to differential distributions, beginning with the invariant mass of the diphoton system, $m_{\gamma \gamma}$, shown in Figure~\ref{fig:mgamgam}. In the upper pane of this plot, we show the LO results. The enhancement due to the presence of virtual top quarks, observed above, can clearly be seen in the high-energy tail, as can the shoulder in the $\sigmaLOt$ distribution at the top pair production threshold of $\mgaga = 2m_t$. In the middle pane, we show the NLO EW \emph{corrections} on a symmetric logarithmic plot, while the lower pane shows the ratio of these corrections with the full LO result, i.e. the one including all six flavors of quarks circulating in the loop, ${\rm d}\sigmaLOqt$.

In the middle pane, we observe the values of $\sigmaNLOllZ$ changing from negative to positive at $\mgaga \approx 225$~GeV, while $\sigmaNLOllW$ changes sign at $\mgaga \approx 260$~GeV, echoing our observations regarding Table~\ref{tab:xsecs}. All contributions involving massive amplitudes display a characteristic shoulder at the $2m_t$ threshold, while the $\sigmaNLOllW$ and $\sigmaNLOtlW$ lines show a similar shoulder at $\mgaga=2m_W$. These are associated with the $\PLfour$ and $\NPLone$ integral families (see Fig.~\ref{fig:integral_families}); as mentioned in \Sec\ref{sec:details_of_two_loop_calc},  these diagrams are absent for virtual $Z$ bosons and so there is no corresponding shoulder in $\sigmaNLOllZ$ or $\sigmaNLOtlZ$.  Interesting, $\sigmaNLOtlW$ changes sign from negative to positive just before the threshold at $\mgaga \approx 325$~GeV, and the effect of crossing this threshold is to make this contribution negative again. In the high energy regime, the values from virtual photons and $Z$ bosons coincide, and the ratio of contributions arising from massless and massive one-loop amplitudes becomes roughly constant for the $W$, $Z$, and $\gamma$ contributions. 

Looking at the lower pane, we see that, while the NLO EW correction to the fiducial cross section in the LM window is small, it does rise to above 1\% at $\mgaga \approx 160$~GeV and thus can result in a small shape change. It becomes negative at $\mgaga \approx 260$~GeV and amounts to around $-6\%$ on the far right of the distribution. These results are consistent with those of Ref.~\cite{Chen:2026rls}, who observe a roughly $-10\%$ effect at $\mgaga = 1 $ TeV. However, this reference considered the \emph{full} NLO EW corrections. Based on our results, we can conclude that the largest contribution arises from two-loop EW amplitudes with massless internal quarks. As these are substantially simpler to compute than their massive-quark counterparts, this conclusion could be useful in extending NLO EW accuracy to other processes in which neutrally-charged EW bosons are produced in gluon fusion, e.g. $gg \to ZZ$ or $gg \to Z\gamma$.

\begin{figure}
    \centering
    \includegraphics[width=0.45\linewidth]{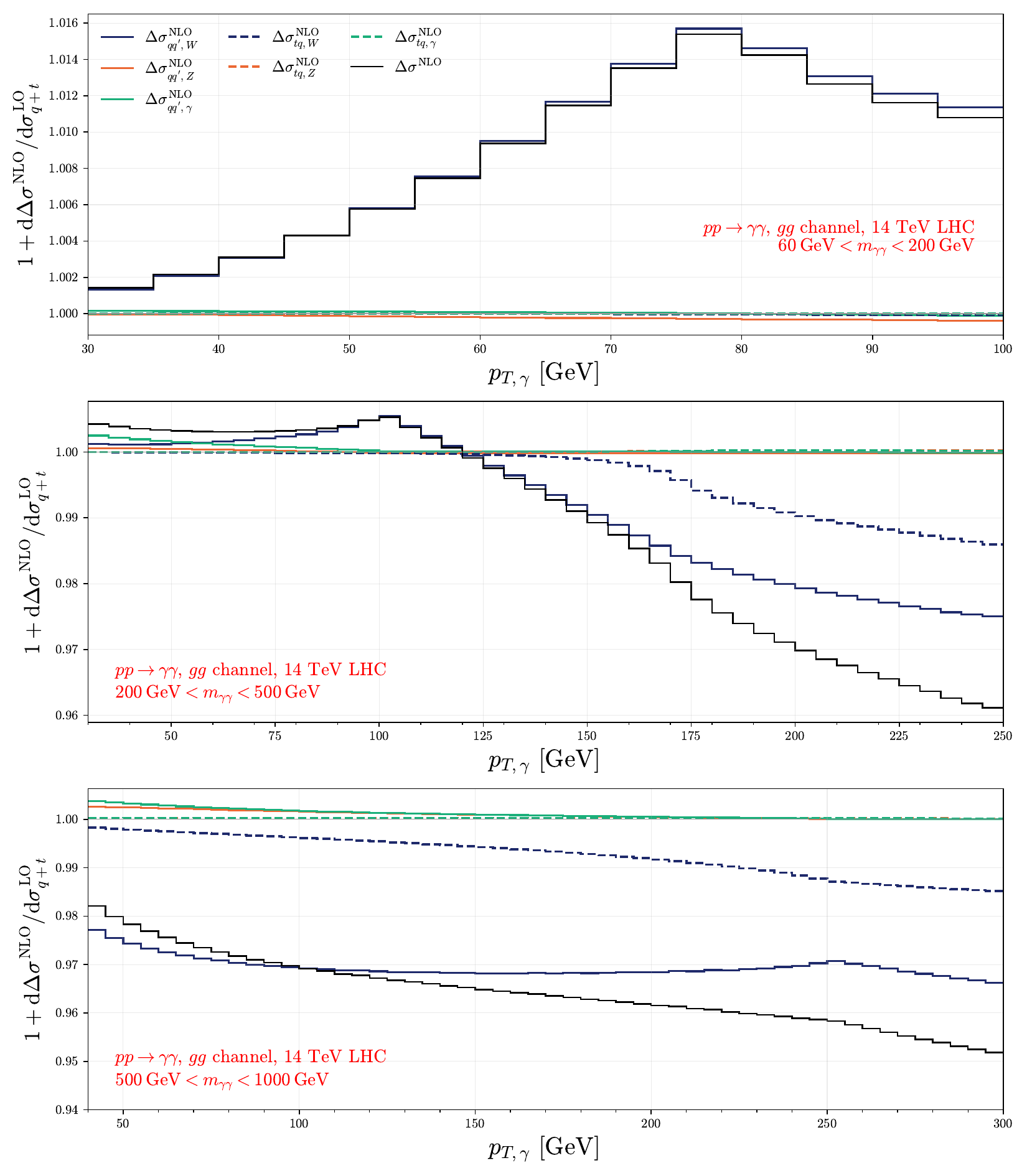}
    \includegraphics[width=0.45\linewidth]{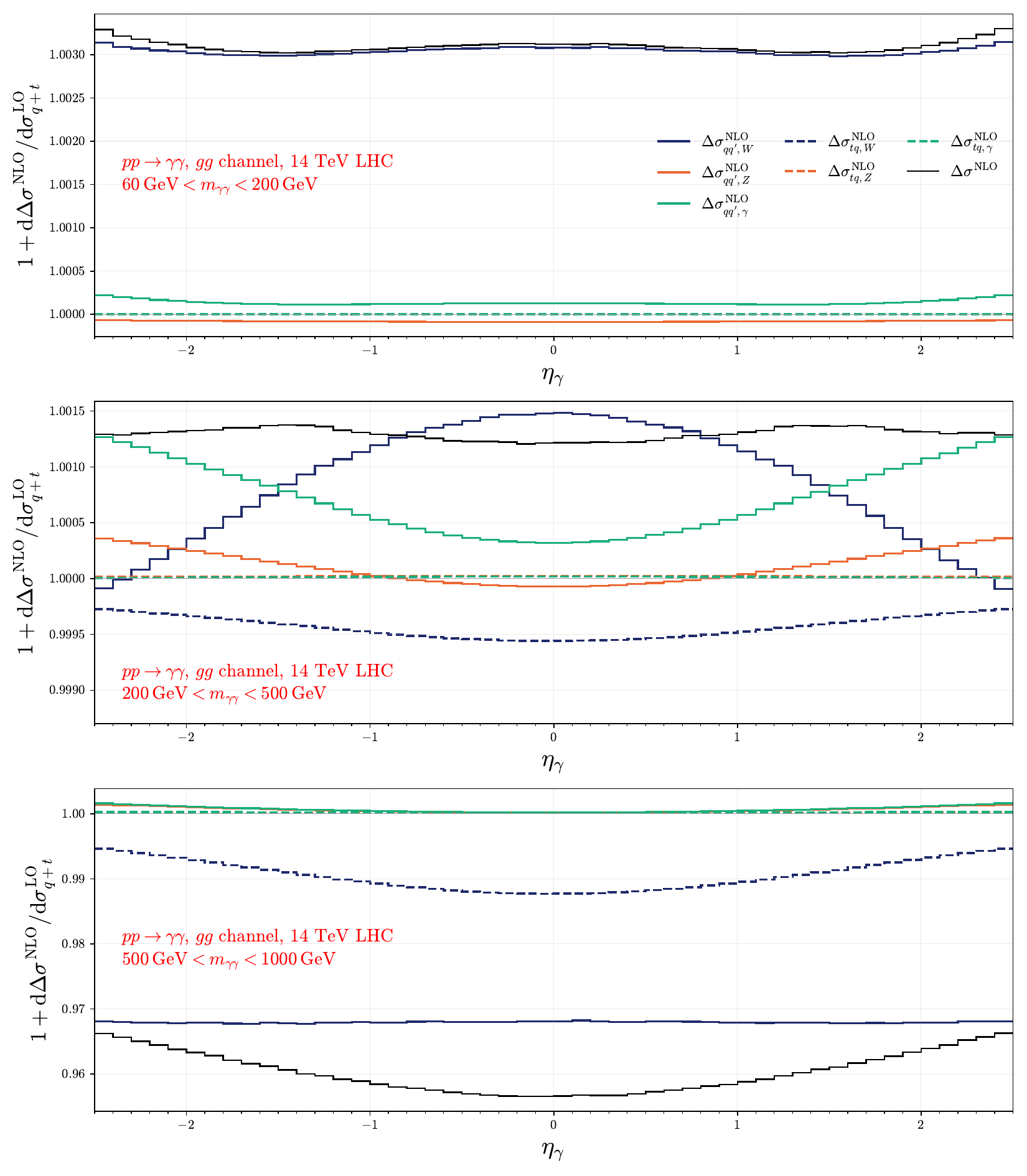}
    \caption{NLO EW corrections to the transverse photon momentum $p_{T,\gamma}$ (left) and photon pseudorapidity $\eta_{\gamma}$ (right) in the process $gg \to \gamma \gamma$ at the 14 TeV LHC. The ratio of the NLO EW corrections, evaluated with different combinations of virtual EW bosons and massless/massive quark loops, are shown for three intervals in the invariant mass $\mgaga$. See text for details.}
    \label{fig:pT_and_eta}
\end{figure}

We turn now to differential distributions for a single photon. In Fig.~\ref{fig:pT_and_eta}~(left), we show the differential ratio of the NLO EW corrections to the full LO result ${\rm d} \sigmaLOqt$ for the transverse momentum of the photon, $\pTgam$. The upper, middle, and lower panes correspond to the lower, intermediate, and high mass windows, respectively. We observe that the NLO EW corrections reach their maximum at $\pTgam \approx 80$~GeV in the low mass window, and are, as before, dominated by the $\sigmaNLOllW$ values. In the middle pane, we see a kinematic feature at $\pTgam = 100$~GeV. This can be explained by noting that the majority of the events in this mass range are in the lowest $\mgaga$ bin with $\mgaga \approx 200$~GeV, and that the kinematic restriction $\pTgam < 2 \mgaga$ means that these events can only contribute to the $\pTgam$ spectrum below $\pTgam = 100$~GeV. Higher values of $\pTgam$ can therefore only be populated by higher-mass bins, and this transition explains the behavior near $\pTgam = 100$~GeV. A similar explanation accounts for the feature in the lower plots near $\pTgam = 250$~GeV. 

In the middle pane, we can see many of the features of the Fig.~\ref{fig:mgamgam} repeated, e.g. the transition from positive to negative corrections at $\pTgam \approx 125$~GeV. We also observe fairly large corrections, at the level of $-4\%$, in the high-$\pTgam$ tail, corresponding to the values shown in Fig.~\ref{fig:mgamgam} for $\mgaga \approx 500$~GeV. Finally, we note that, in the high-mass region displayed in the lower pane, we have NLO EW corrections at the level of $-2\%$ even in the lower $\pTgam$ bins, and this number reaches around $-5\%$ in the right-hand tail, again consistent with the behavior of the $\mgaga$ distribution.

The pseudorapidity distribution of one of the photons is shown in Fig.~\ref{fig:pT_and_eta} (right), in the same three invariant mass windows. The dominant $\sigmaNLOllW$ distribution is fairly flat in the low and high mass windows, while the magnitude of the subleading $\sigmaNLOtlW$ contribution in the high mass window is slightly enhanced at central rapidities. We observe a richer structure in the intermediate energy region: the $\sigmaNLOllW$ distribution reaches its maximum at central rapidities and becomes negligible at $|\etagam| \approx 2.5$, while $\sigmaNLOllZ$ and $\sigmaNLOllgam$ have the opposite behavior and $\sigmaNLOtlW$ remains approximately flat. The combined effect is that the NLO  EW corrections in this window are roughly constant. 

\begin{figure}
    \centering
    \includegraphics[width=0.8\linewidth]{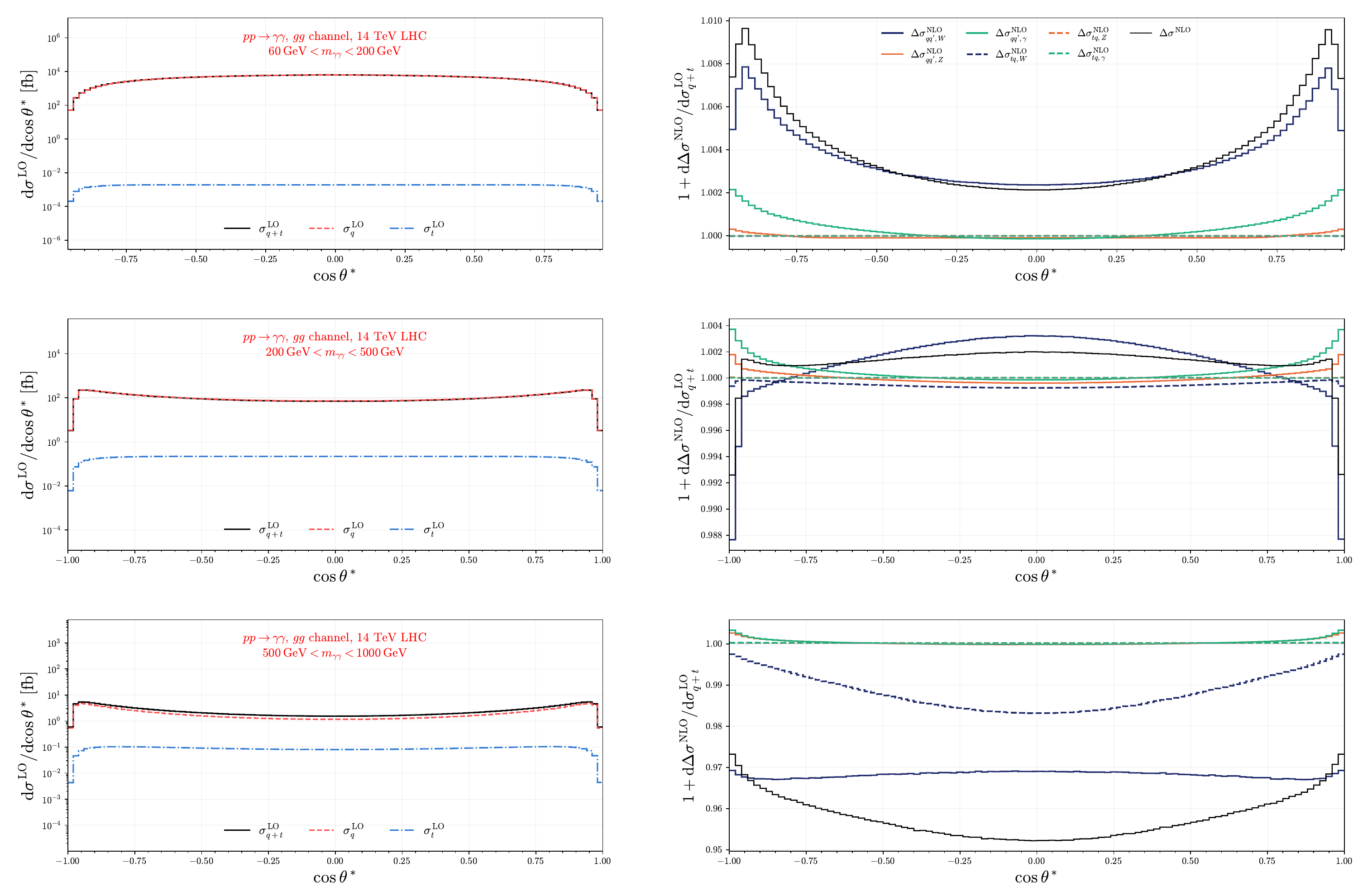}
    \caption{LO results and NLO EW corrections to the Collins-Soper angle $\cos\thetaCS$ in the process $gg \to \gamma \gamma$ at the 14 TeV LHC. The LO results for the three intervals in the invariant mass are shown on the left, while the ratio of the NLO EW corrections, evaluated with different combinations of virtual EW bosons and massless/massive quark loops, are shown on the right. See text for details.}
    \label{fig:CS}
\end{figure}

Finally, in Fig.~\ref{fig:CS} we show the Collins-Soper angle $\thetaCS$, defined  as~\cite{CollinsSoper}
\begin{equation}
    \cos\thetaCS = {\rm sign}(p_{\gamma \gamma,z}) \, \frac{ p^{+}_{\gamma_1} p^{-}_{\gamma_2} - p^{-}_{\gamma_1} p^{+}_{\gamma_2} } {\mgaga \sqrt{\mgaga^2 + p_{T,\gamma\gamma}}}\, ,
\end{equation}
where $p_{\gamma_{i}}^{\pm} = E_{\gamma_i} \pm p_{z,\gamma_i}$ and  $p_{\gamma \gamma,z}$ is the $z$-component of the momentum of the diphoton system. We note that, since we only deal with Born-like kinematics, the above expression reduces to
\begin{equation}
    \cos\thetaCS = {\rm sign}(p_{\gamma \gamma,z}) \, \tanh\left( \frac{\eta_{\gamma_1} - \eta_{\gamma_2}}{2}\right) \, .
    \end{equation}
In the low mass window (upper pane), the correction is flat for values of $|\cos\thetaCS| \lesssim 0.5$, but becomes peaked at either side of the distribution. Interestingly, the $\sigmaNLOllgam$ contribution becomes relevant at these values. As we move to the higher mass windows, the shape of $\cos\thetaCS$ inverts (see left-hand plots), so that it peaks for $|\cos\thetaCS| \approx 1$. In the intermediate mass region (middle pane), we see competing effects of the different NLO EW contributions: $\sigmaNLOllW$ reduces the rate at large $|\cos\thetaCS|$ while $\sigmaNLOllgam$ and $\sigmaNLOllZ$ increase it, leading to a fairly flat overall correction. In the HM region (lower pane), the correction due to $\sigmaNLOllW$ is largely flat, whereas that due to $\sigmaNLOtlW$ is larger for small values of $\cos\thetaCS$. These results underline the importance of including subleading corrections of this kind when investigating differential distributions, particularly in the high-energy regime.

\section{Conclusion}
\label{sec:concl}

We have studied the electroweak corrections to the loop-induced process $gg \to \gamma \gamma$, paying particular attention to the interplay between massless two-loop amplitudes and massless and massive one-loop amplitude. Our results are consistent with, and help clarify and extend, recent theoretical calculations along the same lines~\cite{Fiore:2025nlp,Chen:2026rls}.

From a technical point of view, the main challenge is the numerical evaluation of a large subset of the two-loop master integrals, which include integrals that are cannot be expressed in terms of generalized polylogarithms. We achieved this by using a Frobenius expansion and constructing a two-dimensional grid in invariants $s$ and $t$ and using a straightforward polynomial interpolation to compute off-grid points during Monte Carlo integration. We validated this procedure using the known one-loop (LO) amplitudes and confirmed that the uncertainty arising from the interpolation is negligible from a phenomenological point of view. 

We analyzed the different contributions arising from virtual $\gamma$, $Z$ and $W$ bosons in three invariant-mass windows, and find that the latter is dominant in all of them. However, in the lower mass window, the dominant contribution arises from the interference of one- and two-loop amplitudes with massless virtual quarks, whereas in the high mass tail, the interference between massive one-loop and massless two-loop amplitudes becomes important, contributing around 20\% of the NLO EW corrections. This emphasizes the importance of including massive quark loops when considering the high-energy regime, but also suggests that a substantial part of this contribution can be obtained from the interference of massive one-loop and massless two-loop amplitudes. Given that two-loop amplitudes with internal masses can be challenging to compute, this has implications for approximating NLO EW corrections to other gluon-induced production of neutral particles, e.g. $gg \to ZZ$ and $gg\to Z\gamma$. 

We also presented the differential distribution for the Collins-Soper angle for the first time at this perturbative order, and observe that the NLO EW corrections to the $gg \to \gamma \gamma$ can induce a small but relevant shape change for this observable in the high energy window defined by $500~{\rm GeV} < \mgaga < 1000~{\rm GeV}$.

We have made our massless quark amplitudes public in the form of analytic expressions (for virtual photon) and interpolation grids (for virtual $W$ and $Z$ bosons) as ancillary files. Analytic expressions for the threshold expansion of the two-loop QED amplitude with top quarks, as well as interpolation grids for this contribution in the remainder of the phase space, are available from the authors on request. As final comment, we remark that the master integrals considered in this paper form a subset of those relevant for the  computation of the mixed QCD-EW $\mathcal{O}(\alpha_s \alpha)$ corrections to diphoton production in quark-antiquark annihilation. We look forward to calculating these corrections in the near future.
\\
\\

{\bf Acknowledgments:} We are grateful for support from the Italian Ministry of Universities and Research (MUR) through grant PRIN2022BCXSW9. We would like to thank J. Huston for granting us access to the Michigan State University HPC cluster.

\newpage
\bibliographystyle{JHEP}
\bibliography{main.bib}

\end{document}